\documentclass[pdflatex,sn-mathphys-num]{sn-jnl}

\usepackage{graphicx}%
\usepackage{multirow}%
\usepackage{amsmath,amssymb,amsfonts}%
\usepackage{amsthm}%
\usepackage{mathrsfs}%
\usepackage[title]{appendix}%
\usepackage{xcolor}%
\usepackage{textcomp}%
\usepackage{manyfoot}%
\usepackage{booktabs}%
\usepackage{algorithm}%
\usepackage{algorithmicx}%
\usepackage{algpseudocode}%
\usepackage{listings}%

\theoremstyle{thmstyleone}%
\theoremstyle{thmstyletwo}%

\theoremstyle{thmstylethree}%

\begin{document}

\title[hoosier\_model: A Differentiable Physics-Based Seasonal Forecast Earth System Model Built from Scratch In Less Than a Year]{hoosier\_model: A Differentiable Physics-Based Seasonal Forecast Earth System Model Built from Scratch In Less Than a Year}


\author*[1,2]{\fnm{Travis A.} \sur{O'Brien}}\email{obrienta@iu.edu}

\author[1]{\fnm{Ben} \sur{Kravitz}}\email{bkravitz@iu.edu}

\author[1]{\fnm{Paul W.} \sur{Staten}}\email{pwstaten@iu.edu}

\author[1]{\fnm{David A.} \sur{Lilien}}\email{dlilien@iu.edu}

\author[1]{\fnm{Chanh} \sur{Kieu}}\email{ckieu@iu.edu}

\affil*[1]{\orgdiv{Department of Earth and Atmospheric Sciences}, \orgname{Indiana University}, \orgaddress{\street{1001 E. 10th St}, \city{Bloomington}, \postcode{47405}, \state{Indiana}, \country{United States of America}}}

\affil[2]{\orgdiv{Climate and Ecosystem Sciences Division}, \orgname{Lawrence Berkeley National Lab}, \orgaddress{\street{1 Cyclotron Rd}, \city{Berkeley}, \postcode{94705}, \state{California}, \country{United States of America}}}



\abstract{Comprehensive Earth System Models (ESMs) take person-millennia to develop and validate, limiting the variety of models available, incorporation of new science, and adaptation to advances in computing. Deep learning neural network models for weather and climate are being developed to speed up these processes, but they have a long way to go before they are trustworthy. Here we demonstrate the creation of a full-fledged physics-based ESM in less than a year by a small team via targeted, systematic use of agentic AI. We demonstrate that this model can produce seasonal forecasts with skill and run times comparable to existing physics-based models. Agentic ESM development cannot replace large modeling teams, but rather relies on and complements their work, greatly expanding the research and education missions that Earth System Modeling can accomplish.}




\maketitle

\section{Introduction}\label{sec:introduction} 

In the past two years, artificial intelligence (AI) has revolutionized weather and climate research and operational practice \citep{BenBouallegue2024,Bi2023,Lam2023}. Current global AI models outperform physics-based models in a range of weather and climate metrics~\citep{Lam2023,Price2024,Kochkov2024}, particularly on shorter timescales~\citep{Rasp2024}. But AI forecast remain limited---at present---in terms of physical interpretability and in terms of the skill of the Earth System Models (ESMs) on which they are trained. More recently, large language models are simultaneously transforming model development and analysis cycles~\citep{Gentine2026}. AI coding assistance, which until recently was largely limited to context-aware auto-completion, now enables improved code quality control, maintenance, and deployment. Building on this progress of agentic AI in code generation \citep{Jimenez2023}, a number of recent studies have proposed a development approach that employs agentic AI to generate code, an approach that maximizes GPU capability, adopts modern software workflows, and opens development to researchers and teams beyond the traditional Fortran-and-HPC community.

\begin{figure}
    \centering
    \includegraphics[width=0.9\linewidth]{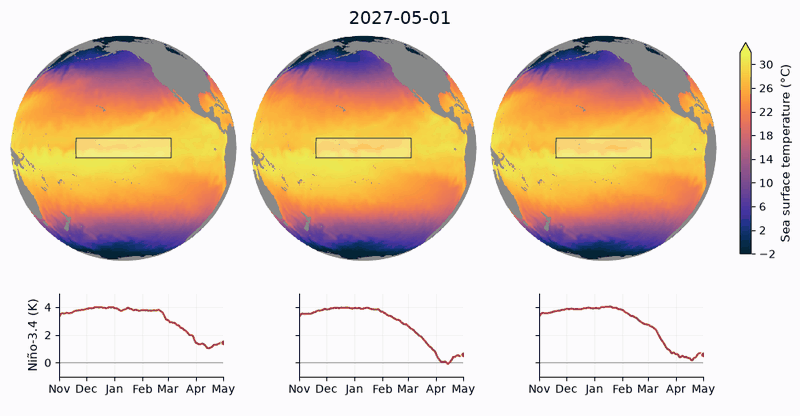}
    \caption{(top) Snapshots of sea surface temperature from the sixth month of three independent ensemble members of hoosier\_model run at approximately 100~km resolution in the atmosphere and 50~km resolution in the ocean. (bottom) The evolution of the Ni\~{n}o-3.4 index (initialized Nov 2, 2026) in the three ensemble members. }
    \label{fig:s2sdemo}
\end{figure}

We developed a new Earth System Model (ESM), targeted at subseasonal-to-seasonal prediction, from scratch: hoosier\_model (named after the mascot of Indiana University). This physics-based model runs fully on GPU (or CPU, if needed), is differentiable, and features coupled atmosphere, land, ocean, and ice models. The entire process, from conception to the first seasonal forecast with hoosier\_model (see Figure~\ref{fig:s2sdemo}), took approximately eight months with a team of five professors.

That timeline would have sounded implausible a year ago. Contemporary ESMs are built over the course of decades, with teams on the order of 100 people. The Community Earth System Model, one of the most widely used ESMs, has required approximately a person-millennium of effort to develop to its current state (William D. Collins, personal communication). In the past year, however, rapid advances in agentic AI have reduced the time required to produce code by orders of magnitude. We built this new ESM by employing agentic artificial intelligence in a targeted and systematic way.


Given the number of weather and climate models that currently exist, and given the current proliferation of AI weather/climate model emulators, why do this at all? We argue there are several important gaps that motivate creating a new model:

\begin{enumerate}
    \item Differentiable physics-based weather/climate models are an emerging forefront of Earth System Modeling \citep[][although linear adjoint models in some modeling systems provide an analogous---albeit limited---capability]{Gentine2026}. 
    \item The learning curves of research-grade models are steep, often rendering them impractical for use in educational settings.
    \item AI weather/climate models currently suffer from lack of trust and interpretability, in part because they are so detached from how physically-based models are developed and operated.
    \item Trends in high-performance computing are shifting computational resources towards GPUs, whereas traditional physics-based models are designed to run on CPUs (with some notable exceptions).
    \item Demonstrating that a small team can create a new physics-based weather/climate model from scratch in a short amount of time (as \citet{Gentine2026} have also done) will completely revolutionize future model development.
\end{enumerate}

\begin{figure}
    \centering
    \includegraphics[width=1.0\linewidth]{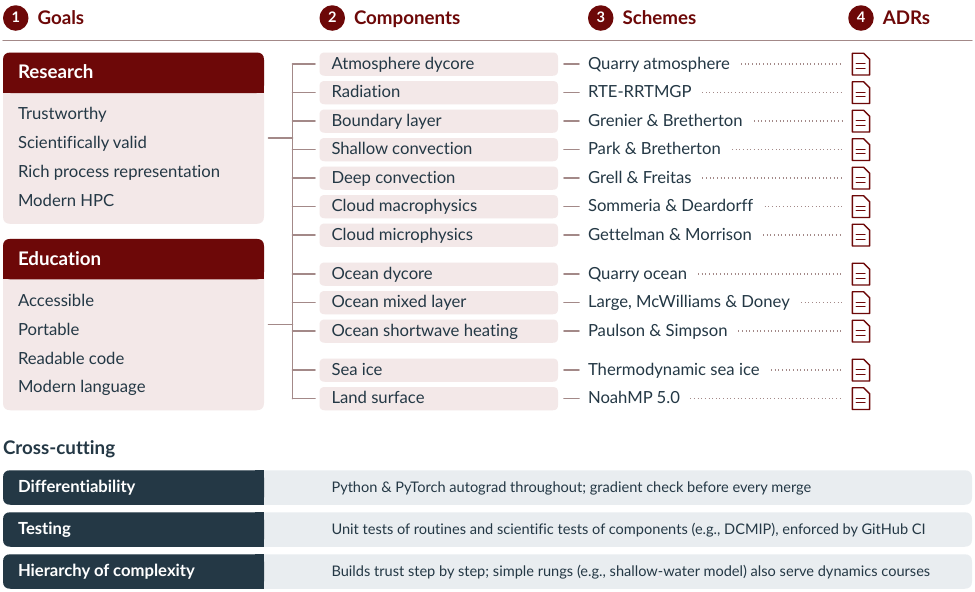} \\
    \includegraphics[width=1.0\linewidth]{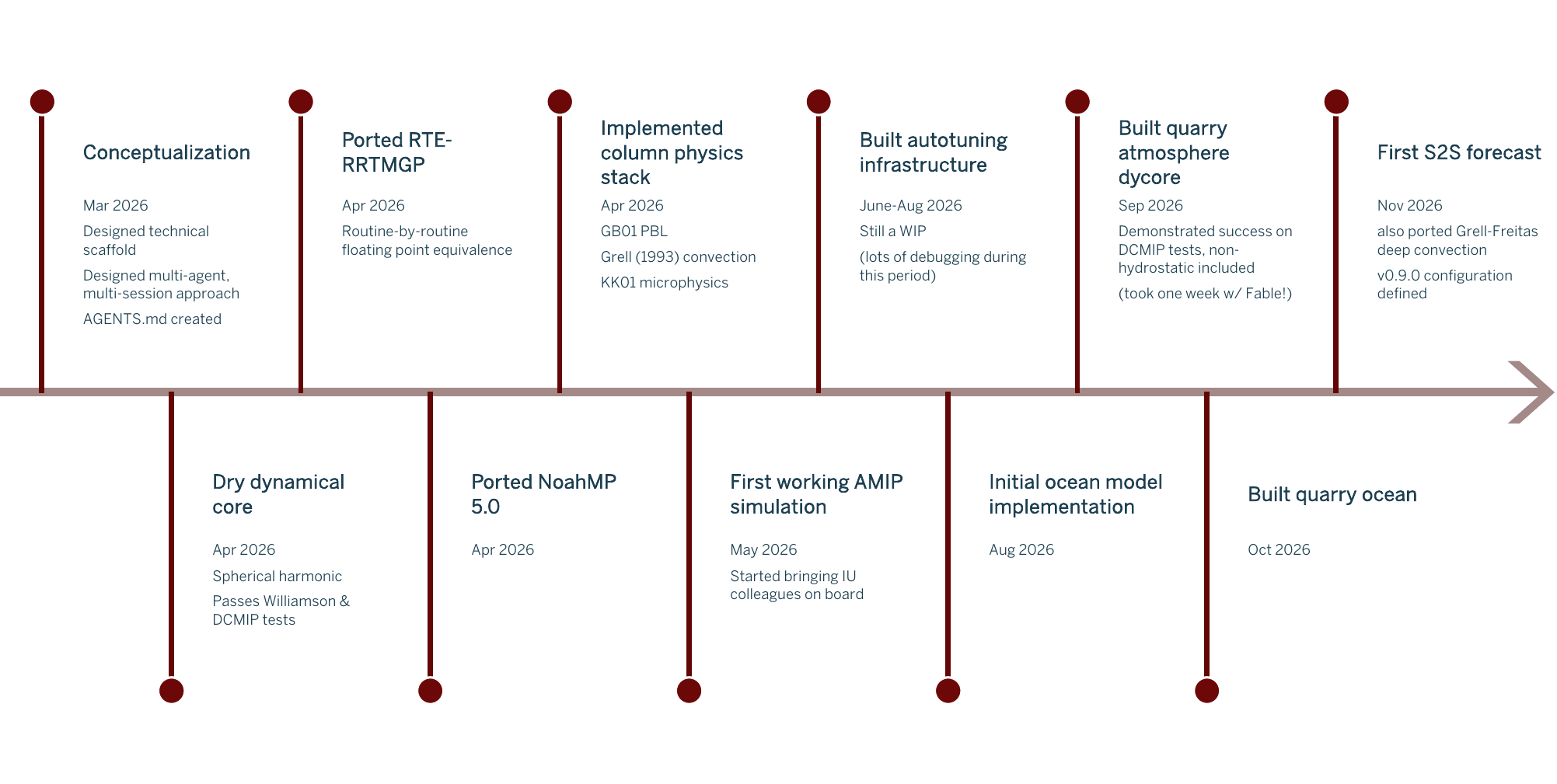} \\
    \caption{(top) Objectives and the specific architectural design decisions that they motivated. (bottom) Timeline of hoosier\_model development.}
    \label{fig:timeline}
\end{figure}

These gaps require not only specific architectural design decisions, but also specific ways of approaching all aspects of development, making the idea of retrofitting an existing model prohibitive (Figure~\ref{fig:timeline}).

Before going further in describing the creation of this new model, and our approach to developing it and establishing its credibility, we need to clearly state a critical point.  Modeling centers, like the National Center for Atmospheric Research, will continue to be \emph{absolutely essential} for leading model development in this new age of AI-assisted model development.  Small teams using agentic AI serve as complements to large modeling centers, not replacements.
In particular, centers still play a major role in coordinating extensive model verifications, new physical parameterization development, and cross-model validation or benchmarking, which are essential for ensuring that the trust that numerical models have earned is not eroded as the role played by AI in development increases.
We expand on this point further in the Discussion section.

\section{Establishing Trust in Agentic Coding} 

Given that agentic AI can produce plausible but subtly wrong outputs (hallucinations), establishing trust was central to our development approach. We documented the model's goals (Figure~\ref{fig:timeline}) and the operating policies for agentic AI. Development plans form a hierarchy from overall project goals to individual model components and their schemes, development, testing, and validation procedures. These ``architecture decision records'' (ADRs) guide the agents; each agent is instructed to read the relevant ADRs before beginning work, and changes to them require explicit human approval. This helps ensure that agents approach development of hoosier\_model consistently.

We used two approaches to build trust in model components: a porting approach for existing code translated from another language (the sub-grid-scale parameterizations and land surface model), and a hierarchical development and validation approach for novel components (the atmospheric and ocean dynamical cores).

\paragraph{The porting approach} For model components that we port from existing code, trust depends on the trust implied by a well-tested external code. Nevertheless, verification requires systematically demonstrating equivalence with the original code. We utilize a ``code oracle'' approach, similar to \citet{Gentine2026}, that involves both building a Python ``harness'' around the original code, such that it can be invoked from within Python regardless of the original language, and a full port of the original code to Python/PyTorch. These two pieces are then iteratively run and fixed until, given identical inputs, their outputs are equivalent to within floating-point precision. This concept of porting codes is not new, but the rapidity with which agentic AI can produce and test code makes porting code a minor step in development, as long as the AI agent has good guidance on how to approach porting the code. Our port of RTE-RRTMGP \citep{Pincus2009rte_rrtmgp} took approximately one week with the highest-quality public model from Anthropic at the time (Claude Opus 4.7 in April 2026). Our port of the Grell-Freitas deep convection parameterization \citep{Grell2014,Freitas2021} took less than a day using the more advanced Claude Fable 5.2 model in November 2026.

Errors can still arise when coupling a parameterization to the main code. In the first implementation of RTE-RRTMGP, for example, the model top and bottom interfaces were passed in the wrong order, causing severe top-of-atmosphere radiative balance errors in a hindcast. The error was caught during diagnosis. Such errors are mitigated through adversarial review by an ``independent'' agent (one without the implementing agent's context) and through testing across a hierarchy of complexity. At the time, adversarial review had not yet been required systematically; built-in testing and validation provide further opportunities to catch errors.


\paragraph{The hierarchical development \& validation approach} For components without a reference implementation, we build trust through systematic tests and benchmarks at increasing levels of complexity, as modeling centers do. For the current version of hoosier\_model, this approach was used for the atmospheric and ocean dynamical cores. Atmospheric core development follows a standardized protocol, beginning with shallow-water tests on the sphere \citep{Williamson1992} that check horizontal dynamics, such as tracer transport and the surface-parallel Coriolis force. Further tests probe increasingly demanding properties: whether an advected tracer returns to its starting point at the expected frequency, and whether a geostrophically balanced state remains balanced over topography. Vertical dynamics are then tested using a hierarchy developed through the Dynamical Core Model Intercomparison Project \citep{Ullrich2017}; some tests have analytical solutions, while others compare results across dynamical cores.

For the ocean dynamical core, \citet{Gentine2026} correctly note that the ocean modeling community has not yet developed an equally robust test suite. We used ocean tests documented in the literature and drew on the better-developed atmospheric test suite because the two cores share many numerical approximations.

\paragraph{Validation documents} For every component, we produce ``validation docs'' describing how its validity was established, with supporting artifacts such as plots. These documents are reproducible: they record code provenance (including the commit, input hashes, and machine architecture), and the repository contains the code needed to reproduce the simulations and artifacts. This allows independent users to verify results and lets us regenerate the documents as the code changes, tracking the effects of those changes.

\paragraph{The agentic development process}
Features were developed in branches and pull requests. Before merging, each had to pass ``gate tests,'' including comparisons with published literature or bitwise comparisons with existing implementations where possible, differentiability checks, and cross-platform compatibility checks. Results were reported and reviewed by a human. As features were added, their tests became part of the gate suite, which GitHub policies required to pass in continuous integration (CI) before changes could be merged.

Because agentic AI produces code rapidly, validation accounted for much of the development time, and computing time was the largest bottleneck. Portability helped: lightweight components and elementary tests ran on workstations, while larger or longer tests ran on CPUs or GPUs at the Indiana University HPC and the National Energy Research Scientific Computing Center (NERSC).


\section{Results}

\subsection{The HMv0.9.1 model configuration}\label{ssec:configuration}

\begin{figure}
    \centering
    \includegraphics[width=\linewidth]{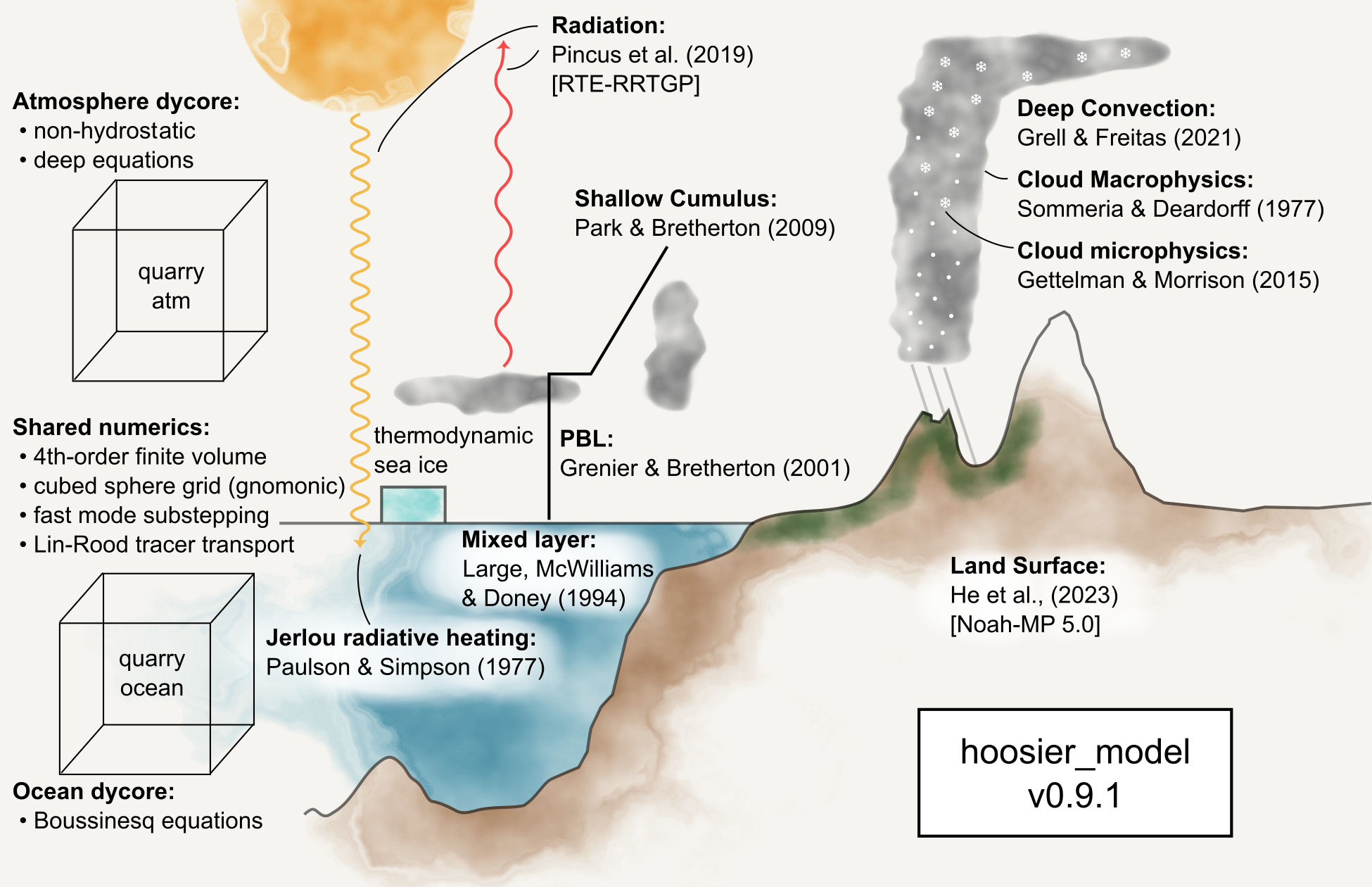}
    \caption{A diagram depicting the model components in hoosier\_model v0.9.1.}
    \label{fig:configuration}
\end{figure}

Over the eight months of developing hoosier\_model, we incorporated a variety of options, including two separate atmospheric dynamical cores, multiple parameterizations of sub-grid-scale fluxes (radiation, turbulence, and both shallow and deep convection), an ability to run the atmospheric model in limited-area configurations (including a large-eddy-permitting configuration), and a prototype data assimilation system. In a sense, this is similar to the legoESM approach employed by \citet{Gentine2026}; however, our primary goal in including these options differs distinctly from that of legoESM, which provides a highly configurable model. Rather, we implemented these options in pursuit of a model configuration that is demonstrably successful at S2S prediction. In the end, we settled on a fixed configuration for the purposes of subseasonal-to-seasonal forecasting; we refer to this configuration as \verb:HMv0.9.1: (see Figure~\ref{fig:configuration} for a diagrammatic representation of the configuration).

The initial atmospheric model dycore used a spectral approach based on spherical harmonics. This was the first component of hoosier\_model developed (see Figure~\ref{fig:timeline}); a spectral dycore was chosen partly because of its simplicity to implement and partly because a differentiable spherical harmonics package had recently been developed (\verb:torch_harmonics:; \citet{bonev2023sphericalfourierneuraloperators}). Difficulties associated with conservation and tracer positivity in the spectral model led us to explore implementing an alternate dycore. For the purposes of ultimately having a deep-atmosphere model capable of simulating scales down to cloud-resolving, we chose to implement a custom finite-volume dycore on the gnomonic cubed-sphere grid, based on the non-hydrostatic deep atmosphere equations described by \citet{White2005} and following the design of MCore \citep{Ullrich2012}. We directed an AI agent to mimic the hierarchical development \& validation approach used to build the spectral dycore, including additional non-hydrostatic simulations from DCMIP2016. We were able to iterate with the agent to develop an implementation within approximately two weeks that produces DCMIP test outputs that are comparable to other DCMIP models. We refer to this new dycore as the \emph{quarry atmosphere} dycore. We later implemented an ocean dycore based on the same numerics and grid; we refer to this as the \emph{quarry ocean} dycore.
For the HMv0.9.1 configuration, we chose a horizontal resolution of C96 (cubed-sphere panels are each $96\times96$ grid cells) for the atmosphere, C192 for the ocean, 30 vertical levels in the atmosphere with a model top at approximately 30~km, and 50 vertical levels in the ocean. We refer to this resolution as C96\_L30xC192\_L50, and it corresponds approximately to 100~km horizontal resolution in the atmosphere and 50~km in the ocean.

We chose the RTE-RRTMGP radiation parameterization of \citet{Pincus2009rte_rrtmgp} and the Noah-MP 5.0 land surface model of \citet{He2023} because both are widely used and respected in the modeling community. We chose the turbulence closure model (and planetary boundary layer model) of \citet{Grenier2001} partly because the lead author of hoosier\_model has extensive experience with that parameterization and partly because it and its variants are widely used in several modeling systems. We chose the shallow cumulus parameterization of \citet{Park2009} because of its compatibility with the implemented turbulence closure model. We originally implemented the deep convection parameterization of \citet{Grell1993}, but we later determined that the parameterization was a source of severe biases in the tropical climate that were detrimental to the development of El~Ni\~{n}o events. We then implemented the Grell-Freitas \citep{Grell2014,Freitas2021} deep convection parameterization. 

\subsection{2026 S2S Hindcast and Forecast}\label{ssec:hindcast}

To demonstrate that the coupled hoosier\_model performs comparably to other ESMs, we compare a hindcast of the 2026 El~Ni\~{n}o against publicly available hindcasts from other ESM subseasonal-to-seasonal (S2S) forecast systems.  The El~Ni\~{n}o--Southern Oscillation (ENSO) is a convenient target for evaluating a coupled S2S system, since the evolution of ENSO is an emergent property of the coupled ocean-atmosphere system.

We initialize our hindcast on August 1, 2026 using atmospheric conditions from the ERA5 reanalysis \citep{hersbach2020era5,ecmwf2019era5_ds633} and ocean and sea-ice conditions from the Copernicus Marine global ocean analysis and forecast product (GLOBAL\_ANALYSISFORECAST\_PHY\_001\_024; \citealt{CMEMS2016}); fields from these datasets are interpolated onto the respective atmosphere and ocean grids. 
For the land surface, we employ the offline initialization protocol of GLACE-2 \citep{Koster2011, Richter2022}; we force the land surface model with ERA5 data \citep{hersbach2020era5,ecmwf2019era5_ds633}, cycling the 1979 forcing 32 times and then running forward to the present. The modeled land surface state from August 1, 2026 (simulated on the C48 grid) is remapped to C96 and becomes the land initial condition.


We generated three ensemble members. One member is an unperturbed control. The other two were generated by adding a smooth random perturbation to tropospheric potential temperature (RMS amplitude 0.1~K, horizontal wavelength 2000~km, vertically uniform below 12~km and tapered to zero by 16~km) and white noise to upper-ocean potential temperature (amplitude 0.05~K at the surface, decaying with an e-folding depth of 50~m).

\begin{figure}
    \centering
    \includegraphics[width=\linewidth]{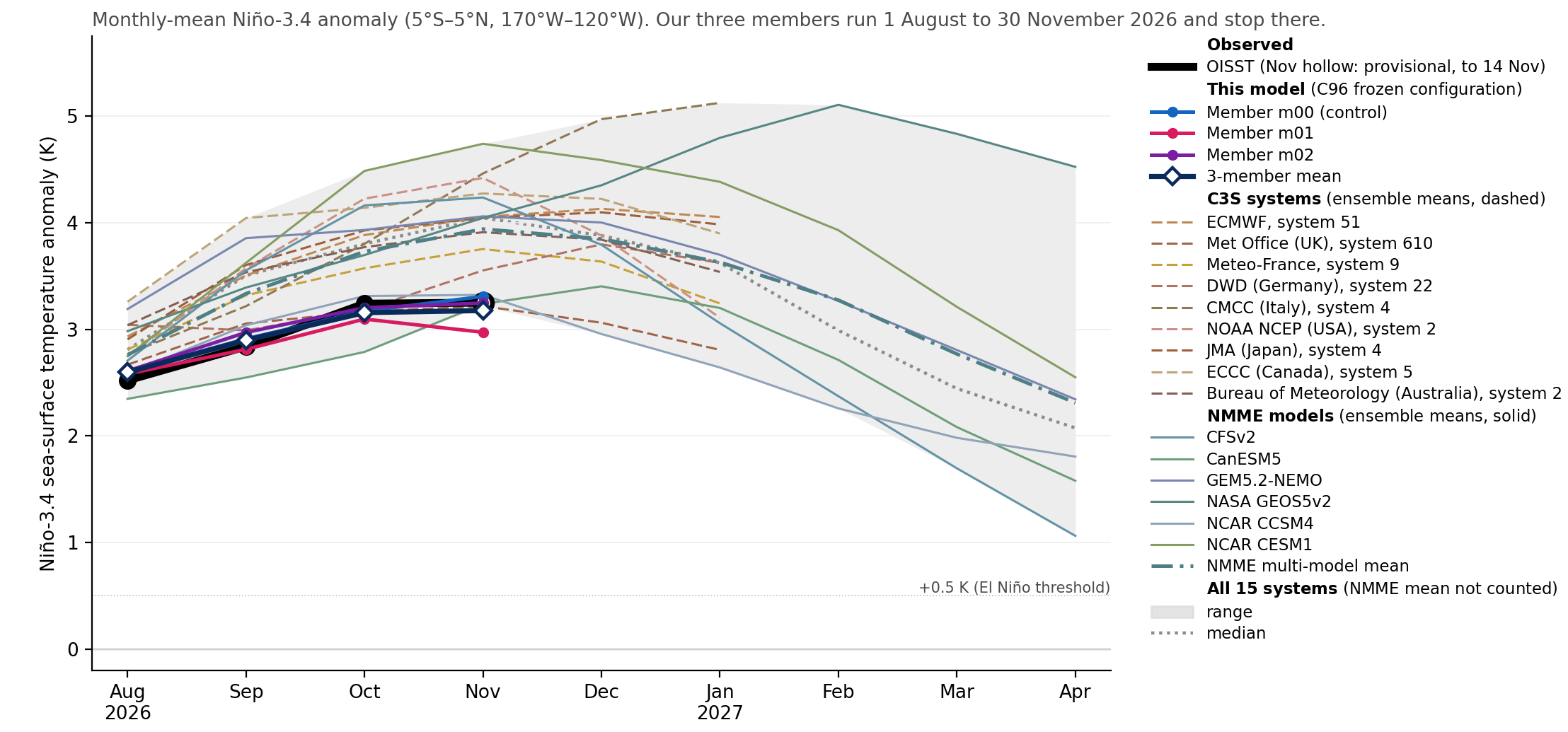}\\
    \includegraphics[width=\linewidth]{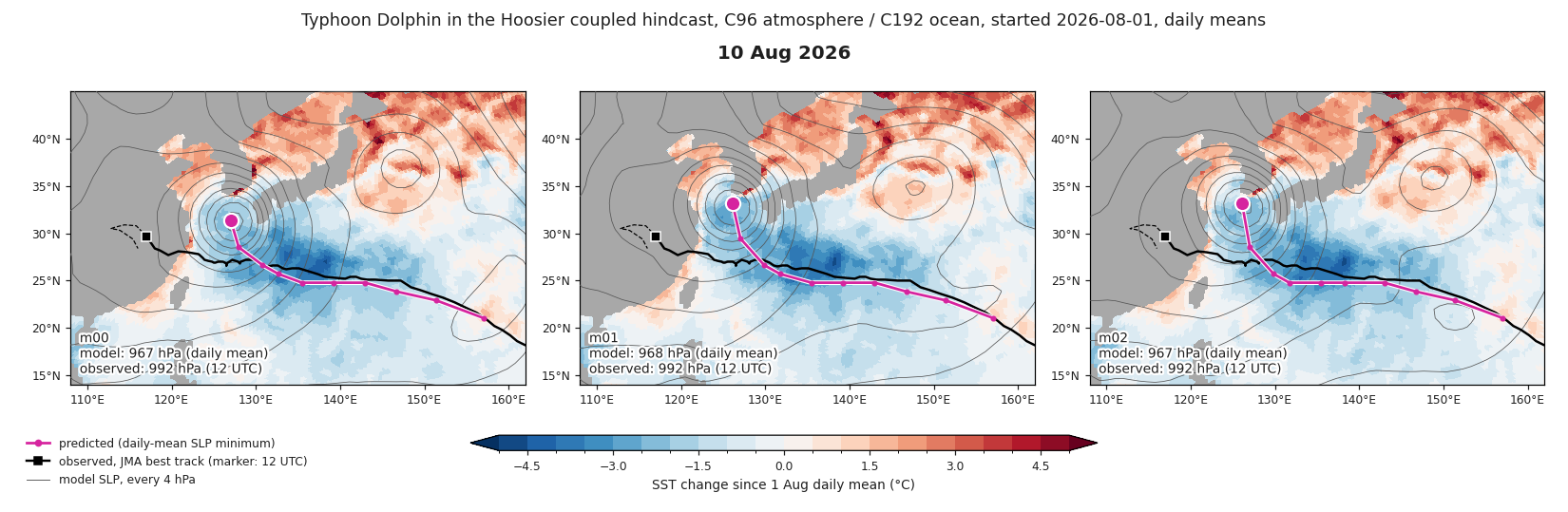}
    \caption{(top) A comparison of the hoosier\_model seasonal hindcast of the 2026 El~Ni\~{n}o with observations (OISST) and with publicly available seasonal forecasts from other physics-based models. All models are initialized on August 1, 2026. Note that the anomaly calculation in hoosier\_model utilizes the OISST climatology as the reference, whereas the other models use their own lead-time-dependent climatologies. (bottom) The observed track of Typhoon Dolphin (black) along with the simulated tracks from the three hoosier\_model ensemble members (pink), overlaid on the simulated change in SST between August 1, 2026 and August 10, 2026.}
    \label{fig:hindcast}
\end{figure}

We compare the Ni\~{n}o-3.4 index from the three HMv0.9.1 members with that from a variety of S2S systems and observations; see Figure~\ref{fig:hindcast}. Note that the S2S anomalies use their lead-dependent hindcast climatology as the reference; since we do not yet have an S2S climatology with HMv0.9.1, we utilize the observed SST climatology for each month as reference. As with the other S2S systems, the hindcast correctly predicts that the Ni\~{n}o-3.4 anomaly increases through November 2026. Our first hindcast with an earlier candidate configuration of hoosier\_model incorrectly predicted a sharp and immediate decline in the index; diagnosing the errors in the tropical climate that caused this decline led us to fix several physics-dynamics coupling errors and to ultimately implement the Grell-Freitas deep convection parameterization.

We used a similar procedure to produce a three-member forecast initialized November 2, 2026, except that the two perturbed members also start from analyses one and two days earlier (lagged initialization). Figure~\ref{fig:s2sdemo} shows snapshots of the SST field at the sixth month of the simulation, as well as the evolution of the Ni\~{n}o-3.4 index (predicting that it holds steady through March 2027 and declines thereafter).

\subsection{Extreme weather: a tropical cyclone case} 
In addition to the S2S demonstration presented above, a natural question is whether the model dynamics can adequately capture extreme weather events at short- to medium-range forecast lead times. This question is relevant to our hoosier\_model developed here, as a well-performing physics-based global model should be capable of representing at least the large-scale characteristics of TCs at a 1-degree resolution, especially their tracks and associated environmental conditions.

In this regard, Figure~\ref{fig:hindcast} presents an example of a TC forecast initialized at 0000 UTC on August 1, 2026, encompassing the entire development of Typhoon Dolphin in the western North Pacific basin. Although our initialization and forecast cycle is designed for a multi-month S2S hindcast, the practical predictability of TC tracks is currently limited to approximately 7--10 days, while that of TC intensity is generally shorter, approximately 5--7 days, owing in part to the intrinsic predictability limits of TC intensity dynamics \citep{KieuMoon2016, Kieu2024}. The selected initialization date includes the full life cycle of Typhoon Dolphin, which made landfall on August 9, 2026, thus providing a useful opportunity to examine the capability of the Hoosier model in capturing this specific type of extreme weather event while operating in its S2S configuration.

Figure~\ref{fig:hindcast} shows that the simulated tracks of Typhoon Dolphin closely follow the observed track during the first seven days of the forecast (each dot along the pink track represents a daily storm position), after which all three ensemble members veer northward. In addition, a negative SST anomaly develops progressively along the simulated TC tracks, indicating the formation of a TC-induced oceanic cold wake. Such cold wakes arise primarily from wind-driven vertical mixing and the entrainment of colder subsurface water into the ocean mixed layer, which indicates the proper ocean coupling in our S2S configuation.  

Note that the simulated central pressure of Dolphin is substantially lower than the corresponding best-track estimates throughout much of its development ($\sim$970~hPa in the simulations versus $\sim$990~hPa in the observations), indicating an underestimation of TC intensity. This intensity bias may be attributed to the relatively coarse model resolution and the choice of physical parameterization schemes optimized for S2S forecast skill rather than TC intensity prediction. Accurately representing TC intensity remains a common challenge for global models, particularly at horizontal grid spacings coarser than approximately 25~km \citep{Davis2018}.

Despite this intensity bias, the overall 7-day track forecast produced by the Hoosier model is encouraging and compares favorably with forecasts from both the NCEP operational forecasting suite and Google's WeatherNext 3 ensemble forecasting system for this case of Dolphin. This agreement suggests that the Hoosier model adequately captures the large-scale atmospheric circulation and environmental steering flows governing TC motion. Although a single forecast cycle is insufficient to establish the overall TC prediction skill of the hoosier\_model, this example provides additional insight into its physical realism and its ability to represent extreme weather events when initialized with real atmospheric conditions. More importantly, these results illustrate the potential of the Hoosier model to capture weather phenomena across a broad range of temporal scales within a unified modeling framework, without requiring a separate configuration specifically optimized for short- to medium-range weather prediction. 


\subsection{Computational Performance from Desktop to HPC}

Given the dual goals of hoosier\_model being useful for both research and education, portability and usability for those purposes are critical.  Portability is ensured through the use of Python and PyTorch. In terms of usability, a key requirement is that the model be computationally performant for both use cases. We leverage PyTorch's native compilation capability to run the model in a way that approaches the computational performance of compiled codes. 

For the research use case, we have achieved a throughput of approximately 10~SYPD with the C96\_L30xC192\_L50 configuration using 120 GPUs across 30 nodes (96 for the atmosphere and 24 for the ocean), with \verb:torch.distributed: and the NVIDIA Collective Communications Library (NCCL) for inter-node communication, on NERSC's Perlmutter system. The HMv0.9.0 configuration, which was the first configuration to produce the ENSO prediction shown in Figure~\ref{fig:hindcast}, ran at approximately 1~SYPD at this resolution, and it scaled poorly to multiple nodes. We achieved this 10~SYPD landmark in HMv0.9.1 by directing an AI agent to pursue 10~SYPD as a goal with two major guidelines. First, it must pursue improvements that do not change the model output (i.e., the output must either be bit-for-bit identical or differ only at the level of floating-point round-off). Second, after non-answer-changing improvements were exhausted, the agent was guided to iterate with the lead author of this paper on potential performance improvements that might be answer-changing. Non-answer-changing improvements primarily included vectorizing loops, allowing larger parts of the model to utilize PyTorch compilation, and reducing inter-node communication. Answer-changing improvements included running the ocean concurrently on its own GPUs (so that the atmosphere sees the ocean surface one coupling interval late), reducing fast-wave sub-stepping (i.e., acoustic wave sub-stepping in the atmosphere, and barotropic wave sub-stepping in the ocean), and holding the horizontal damping term constant during the sub-stepping. These changes improved the speed and introduced chaos-level changes in the ocean-atmosphere dynamics; the evolution of ENSO in the August 1, 2026 hindcast was qualitatively unaltered.

For the education use case, we evaluated a C24\_L30xC24\_L50 resolution variant of the HMv0.9.1 configuration as an example.  We have achieved a throughput of 4 simulated years per day (SYPD) on a desktop gaming PC, using the PC's NVIDIA GeForce RTX 4070 graphics card for computation.  Faster speeds are achievable for atmosphere-only simulations.

The jump from 1~SYPD in HMv0.9.0 to 10~SYPD in HMv0.9.1 took approximately four days using a Claude Fable~5.2 agent as the lead coordinating efforts among multiple sub-agents.

\section{Discussion}
\paragraph{Model verification: } Unlike large research teams that can focus on a broad range of weather and climate phenomena, a small team is often constrained by limited expertise and computational resources. Consequently, our validation of model configurations and developments is presently restricted to a relatively narrow set of well-studied problems, such as ENSO and tropical cyclone (TC) tracks. This inevitably leaves many other weather extremes and aspects of climate sensitivity insufficiently explored to be trustworthy due to resource constraints.

In particular, our model development builds upon existing physical parameterization schemes, which serve as the underlying representations of atmospheric processes that agentic AI seeks to emulate. Therefore, even in an ideal scenario where our model development successfully scales to represent the full complexity of the current ESMs, we may ultimately encounter many of the same fundamental challenges currently faced by comprehensive ESMs.

On the other hand, the high GPU efficiency and differentiability of the hoosier\_model architecture offer a significant advantage: they enable much faster sensitivity analyses and systematic model experiments. These capabilities allow us to obtain rapid diagnostic feedback on model deficiencies and identify potential areas for improvement, often at a much lower computational cost and on much shorter timescales than would be possible with conventional large-scale ESMs. It is thus possible that AI-assisted development will drastically speed the process of bringing a new model in line with the state of the art, with progress beyond that largely as difficult as it has always been.

\paragraph{Physical science-driven experimental design: } The reduction in development time and computational cost by hoosier\_model not only accelerates model refinement, but it also allows researchers to focus on  physical science questions rather than numerical implementation. Often, the short time horizon of graduate studies limits model experiments to those that can be implemented by modifying namelists and input datasets. This is a matter of practicality as much as research design; making deeper edits to a model simulation often requires Earth science graduate students to dive into tens of thousands of lines of Fortran code and to learn the ins and outs of compiling, linking, and optimization. These skills are undoubtedly valuable, but so is each month of a graduate student's limited time in graduate school.

hoosier\_model has the potential to accelerate research by small teams, but the agentic coding paradigm we demonstrate in this work is more generally applicable. Through the rapid creation of hoosier\_model, we have demonstrated that from-scratch design is feasible even for small teams with access to AI agents and sufficient credits. Similarly, through the rapid porting and implementation of existing community parameterizations on multiple systems, we have demonstrated that AI agents can streamline the porting of existing community codebases like CESM. NCAR has gone to great lengths to provide the codebase, the documentation, and training to make the CESM as accessible as possible to research groups who wish to compile and run CESM on their own systems. Agentic AI can help with the computing equivalent of the ``last mile'' problem, further easing the time-consuming tasks of compiling, linking, optimizing, and verifying a model on systems dissimilar from the machine files packaged with CESM.

\paragraph{The issue of access to Agentic AI} hoosier\_model does not require an LLM to be compiled or run. But our agentic paradigm demonstrates that the use of hoosier\_model and pre-existing community codebases is accelerated with the help of agentic AI. Currently, agentic coding is comparatively cheap; our group paid \$200~USD per person per month during this project. But costs are increasing, and free credit allocations by IU (for example) to faculty have tightened during the performance of this work. In order to ensure that research groups with fewer AI resources have comparable access to ESMs, community codebases and training will continue to be vital, as will the continued development of human-centered ESMs, rather than the (possibly easier) creation of ESMs by agents for agents.

\paragraph{Code provenance and our ``from scratch'' claim}
Science relies on the ethical conduct of research. In this work, we claim to have created a new ESM from scratch, but this must be understood in the common usage of the field; models routinely share components and code~\citep{Knutti2013,Kuma2023}. The use of agentic coding means that, while we do our best to cite model components and sources, there may be components of our code that bear a strong resemblance to other code, and it may be impossible to identify the original source or mix of sources blended together by the agent. This is a common challenge of AI in scientific writing, but while papers tend to be hundreds of lines long, climate models can be millions of lines long, so the potential for accidentally-unacknowledged duplication is correspondingly larger. Currently there is not a neat solution to this problem.

\paragraph{Model collapse}
In a community where models share components, model diversity itself is often considered highly desirable. Thus, the growth of a climate model ecosystem is an opportunity presented by agentic AI. But if agentic development supersedes human development (i.e., by large teams), successive generations of climate models may become recursively modeled after a finite pool of existing agentically-produced climate models, which may result in ``model collapse'' \citep{Shumailov2024}. A human-in-the-loop approach like ours and that of \citet{Gentine2026}, where enforced policies lead to unique code, may alleviate this; we posit that continued development and vetting by larger teams is also important.

\paragraph{Agentic wrapper}
Unlike traditional code development, we note that agentic coding introduces additional requirements for cross-checking, validation, linting, or code management, often enforced through CI before changes can be merged. These processes introduce multiple layers of wrappers, validation checks, dependencies, and references, substantially increasing the overall codebase. In some cases, the supporting infrastructure can even exceed the amount of code directly responsible for representing the physical processes.

From an operational perspective, this additional complexity has no overhead effect on the overall model execution. However, it can create challenges from an educational and scientific perspective for understanding physical processes or dynamics. Specifically, users may need to navigate many layers of supporting codes to distinguish the actual implementation of model physics from the infrastructure generated or maintained through agentic coding workflows. For users primarily interested in learning the underlying physics, exploring model formulations, or implementing new physical processes, this additional complexity may present a significant barrier to entry.

We recognize that this overhead is an inherent trade-off of adopting a rigorous agentic development workflow. Although it increases the complexity of the codebase and the learning curve for new users, it is also important for maintaining code quality, reproducibility, workflow consistency, and long-term model stability.

%
%
    
\section{Conclusion}
We present a new fully differentiable physics-based ESM that shows evidence of skill in seasonal forecasting. Through targeted agentic approach, this model has been developed from scratch by five professors in less than a year.  The present version of hoosier\_model primarily and intentionally uses ports of existing physics parameterizations, which was critical both for establishing trust in the model and for our success in developing a working model in such a timeframe. Following the release of hoosier\_model, this framework--and this approach in general--can be the foundation for future model developments by domain experts; e.g., the development of entirely new convection parameterizations.

The model can be downloaded, installed, and initiated relatively quickly. It may be used freely, but with no guarantees. While developed using AI, the model itself is a physics-based numerical model, not a neural network model. Thus, the model has physical credibility even when simulating unrealized states that are out-of-distribution for a neural network. Though the model is much slower than current AI ESMs, its ease of installation, configuration, and instantiation, along with its optimization for GPUs are on par with existing AI ESMs. The ability to rapidly swap between existing components or to add new components expands the types of experiments that can be performed. 

\bmhead{Code availability}

The source code for hoosier\_model will shortly be available at \url{https://github.com/IU-Earth-and-Atmospheric-Sciences/hoosier_model}; it is currently undergoing institutional review prior to public release.

\bmhead{Acknowledgements}

This material is based upon work supported by the U.S. Department of Energy Earth and Environmental Systems Modeling, Regional and Global Model Analysis Program Area (under Contract No. DE-SC0023244 and DE-SC0023519).  This material was also supported by a grant from the Heising-Simons Foundation. This research used resources of the National Energy Research Scientific Computing Center (NERSC), which is supported by the Office of Science of the US Department of Energy under Contract No. DE-AC02-05CH1123. This research was supported in part by Lilly Endowment, Inc., through its support for the Indiana University Pervasive Technology Institute. The Pacific Northwest National Laboratory is operated for Department of Energy by Battelle Memorial Institute under contract DE-AC05-76RL01830. The authors also acknowledge the use of AI-powered tools, including OpenAI’s ChatGPT, for assistance with code development and language refinement during manuscript preparation.

\bibliography{sn-bibliography}

\end{document}